\documentclass[apj,twocolumn]{openjournal}
\usepackage{amsmath}
\usepackage{graphicx}
\usepackage{booktabs}

\usepackage{color}
\usepackage{soul}
\usepackage{placeins}
\usepackage[dvipsnames]{xcolor} 

\usepackage{hyperref}
\usepackage{multirow}
\hypersetup{
    colorlinks=true,
    citecolor=violet,
    linkcolor=teal
}

\usepackage{natbib}
\usepackage{makecell}

\usepackage{orcidlink}

\renewcommand{\arraystretch}{1.2}  
\usepackage{listings}
\usepackage{color}
\definecolor{dkgreen}{rgb}{0,0.6,0}
\definecolor{gray}{rgb}{0.5,0.5,0.5}
\definecolor{mauve}{rgb}{0.58,0,0.82}
\definecolor{golden}{rgb}{0.86,0.65,0.01}
\usepackage{xspace}
\newcommand{\msun}{$M_\odot$\xspace}
\newcommand{\A}{$\mathcal{A}_2$\xspace}

\newcommand{\NBH}{1 }
\newcommand{\NNS}{27 }
\providecommand{\wdwd}{WD-WD\xspace}
\providecommand{\wdns}{WD-NS\xspace}
\providecommand{\wdbh}{WD-BH\xspace}

\begin{document}


\title{Identification of  \NBH white dwarf -- black hole and \NNS white dwarf -- neutron star binary candidates in  {\it Gaia} DR4}

\author{Gijs Nelemans\,\orcidlink{0000-0002-0752-2974}$^{1,2,3}$}
\author{James Munday\,\orcidlink{0000-0002-1872-5398}$^{4}$}
\author{Paul Groot\,\orcidlink{0000-0002-4488-726X}$^{1,5,6}$}
\author{Anthony G. A. Brown\,\orcidlink{0000-0002-7419-9679}$^{7}$}

\affiliation{$^1$Department of Astrophysics/IMAPP, Radboud University,  P.O. Box 9010, NL-6500 GL Nijmegen, The Netherlands}
\affiliation{$^2$ Institute of Astronomy, KU Leuven, Celestijnenlaan 200D, B-3001 Leuven, Belgium}
\affiliation{$^3$SRON, Space Research Organisation Netherlands, Niels Bohrweg 4, 2333 CA Leiden, The Netherlands}
\affiliation{$^4$Institute for Physics and Astronomy, University of Potsdam, Karl-Liebknecht-Str. 24/25, 14476 Potsdam, Germany}
\affiliation{$^5$Department of Astronomy and Interuniversity Institute for Data Intensive Astronomy, University of Cape Town, Private Bag X3, 7701, Rondebosch, South Africa }
\affiliation{$^6$South African Astronomical Observatory, PO Box 9, 7935, Observatory, South Africa}
\affiliation{$^7$Leiden University, Leiden Observatory, Einsteinweg 55, 2333 CC Leiden, The Netherlands}
\email{Corresponding author: nelemans@astro.ru.nl}

\begin{abstract}
We use the data from Gaia's Data Release 4 to astrometrically select binaries with white dwarfs as visual primaries and a dark white dwarf, neutron star or black hole companion. We apply the Astrometric Companion Mass Function \A \citep{ACMF} on the data to identify candidate white dwarf -- black hole and white dwarf -- neutron star (\wdns) binaries. We find \NBH candidate that has such high values of \A that it is very likely a binary with black hole companion, as already presented by the Gaia consortium in \cite{GaiaDR4_BH}. In addition, we identify \NNS binaries with possible neutron star companions, including confirmation of the two candidates we identified earlier based on Gaia DR3 data. We fit the masses of the visual primary white dwarfs assuming dark companions and discuss the properties of the systems. Based on the inferred masses of the dark companions, we consider 17 systems as strong candidates, while 10 are more likely double white dwarfs. These strong \wdns star candidates have higher white dwarf masses and higher eccentricities compared to other candidates. Follow-up observations will be needed to confirm the white dwarf masses, and radial velocities are needed to confirm the orbital solutions. 

\end{abstract}

\maketitle

\section{Introduction}
\label{sec:intro}

The Gaia mission \citep{2016A&A...595A...1G} has caused a (steady) revolution in many fields in astrophysics, including binary stars \citep[e.g.][]{ELBADRY2024101694}. One particular example is the discovery of compact objects in non-interacting binaries using astrometry, including black holes (BHs) and neutron stars (NSs) in binaries with (non-degenerate) stars \citep[e.g.][]{2024A&A...686L...2G,2024OJAp....7E..58E,2024MNRAS.529.3729S,2023MNRAS.518.2991S,2019MNRAS.487.5610S}. The astrometric method can also be used for systems with white dwarf (WD) primaries, for which we recently developed a method utilising  the \emph{Astrometric Companion Mass Function}, \A \citep{ACMF}, which is inspired by \citet{2019MNRAS.487.5610S}'s Astrometric Mass Ratio Function for non-degenerate primaries. 

In short, the combination of Gaia measurements -- $\alpha$, the angular size of the semi-major axis of the center of light,  $\varpi$, the parallax, and $P$, the orbital period -- gives
\begin{equation}\label{eq:A2}
    \mathcal{A}_2 = \frac{\alpha}{\varpi}  \left( \frac{P}{{\rm yr}} \right)^{-2/3} ,
\end{equation}
 which, for dark companions, directly equates to a combination of masses
\begin{equation}\label{eq:A2_source}
    \mathcal{A}_2  = M_2^{1/3} \left ( \frac{q} {(1 + q)} \right)^{2/3} \approx  M_2^{1/3}  \mbox{ for } q \gg 1 , 
\end{equation}
where $M_1$ and $M_2$ are the masses of the brighter (primary) and fainter (secondary) star in Solar units. For massive companions such as BHs, \A approaches the cube root of the companion mass. By simulating the values of \A for \wdbh, \wdns and \wdwd binaries as function of the Gaia BP--RP=$(G_\mathrm{BP}-G_\mathrm{RP})$ colour, we showed that \wdns and \wdbh binaries should stand out from \wdwd binaries relatively easily \citep{ACMF} where the \wdwd systems generally have \A $ < 0.7$, \wdns systems lie between $0.7 < \mathcal{A}_2 < 1.2$, and \wdbh systems have \A $>1.4$.  In Gaia DR3, we found two strong \wdns candidates and many \wdwd candidates, but no \wdbh candidates. Here, we apply this method to the new Gaia Data Release 4 \citep{GaiaDR4} that, due to the longer base line and resulting higher accuracy and sensitivity to longer periods, in addition to less stringent quality cuts, is expected to cover a larger part of the population \citep{GaiaDR4_binaries}. We will also study our DR3 candidates in the new data. There is some overlap with the results presented by the Gaia collaboration as performance verification of the DR4 data, discovering 23 binaries with BH companions, including the same \wdbh binary we identify here \citep{GaiaDR4_BH}.

\subsection{Sample selection}
\label{sec:sample}

We select from the Gaia DR4 \verb!nss_two_body_orbit! catalog all objects with parallax larger than 2 mas (i.e. distance smaller than approximately 500pc) and with $M_G > 8.6 + 3.2 (BP-RP)$, which we use to select objects consistent with WD primaries. This yields  983 sources, for which we check if they are also present in DR3 and match the \verb!source_id! values between the catalogs in order to be able to cross reference the sources with the WD properties from \citet{GentileFusillo2021} that are fitted to DR3 data. Virtually all objects are astrometric binaries, with only 15 eclipsing binaries. We concentrate on the 481 orbital solutions that have solution type ``Orbital'', which is the main processing type for binary stars \citep{GaiaDR4_binaries}. In this set, we find 27 objects with matches to two different DR3 \verb!source_id!, where we selected the one that is in the DR3 WD catalog.  To select high-confidence binaries, we select sources with \texttt{significance} greater than 10 and \verb!goodness_of_fit! below 4, based on the recommendation of \citet{2026ApJ..1007..160S}. In addition, we also include systems with \texttt{significance} somewhat lower than 10, rather arbitrarily chose to be higher than 7 plus 485 objects with solution type ``OrbitalAlternative'', which is intended for lower S/N sources \citep{GaiaDR4_binaries}, so we consider these as a secondary sample.

\section{Results: candidate black hole and neutron star companions}
\label{sec:candidates}

\begin{figure}[!tbp]
    \centering
    \includegraphics[width=\columnwidth]{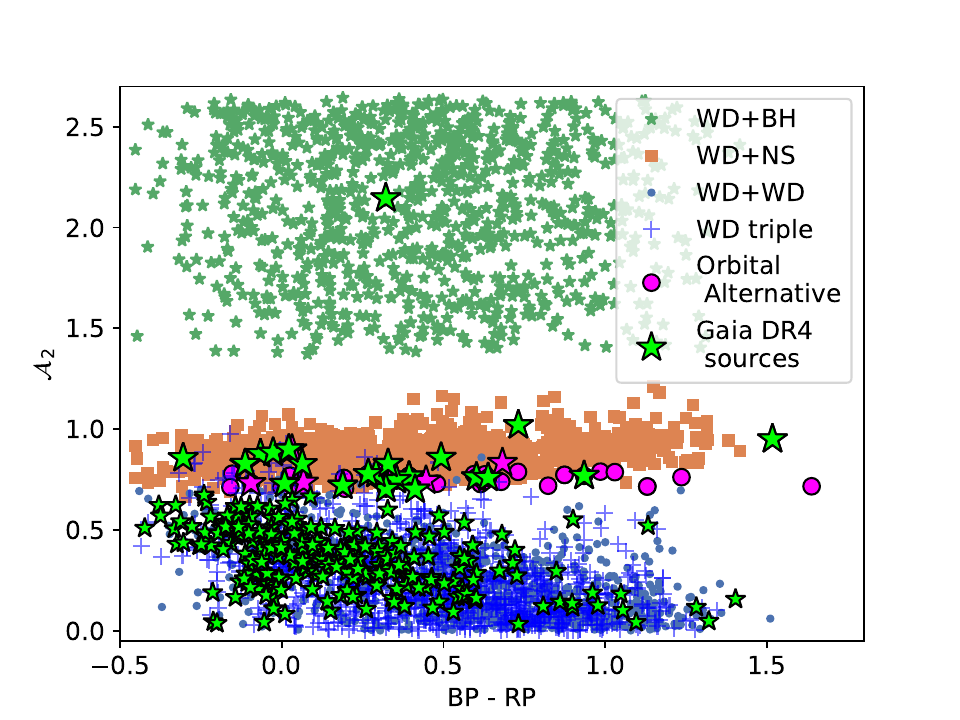}
    \caption{\A as function of the Gaia BP--RP colour for the simulated populations of \wdwd/NS/BH binaries and triple WD sources from \citet[small symbols see legend]{ACMF}. The observed sources from Gaia DR4 are shown as the large green stars. The magenta sources have lower significance of the orbital solution as defined in Sect.\ref{sec:sample} and the "OrbitalAlternative" sources are plotted as the magenta circles. The \wdwd candidates (\A $< 0.7$) are plotted smaller }
    \label{fig:A_BPRP}
\end{figure}

In Fig.~\ref{fig:A_BPRP} we show the new DR4 data on top of the simulations from \citet{ACMF}. The details of the sources are given in Table~\ref{tab:candidates}, while their names, Gaia source id's and positions are given in Table~\ref{tab:more_information} in the appendix. There is \NBH candidate \wdbh system, which was independently reported as a confirmed \wdbh system by the Gaia collaboration {\citep{GaiaDR4_BH}}, \NNS candidate \wdns systems, and many \wdwd (or triple WD) candidates. The magenta stars refer to sources with somewhat lower \texttt{significance} (between 7 and 10), while the magenta circles are the 32 ``OrbitalAlternative'' orbits with \A $> 0.7$ (details in Table~\ref{tab:OrbitalAlternative} in the appendix: 8 systems are also in the primary list where they have very similar orbital solutions, all ``OrbitalAlternative'' solutions have \A between 0.7 and 0.8). In this paper, we focus on the WD-NS/BH candidates from the ``Orbital'' solutions and leave a detailed discussion of the total sample and the \wdwd systems for a forthcoming paper.

\begin{figure}[!tbp]
    \centering
    \includegraphics[width=\columnwidth]{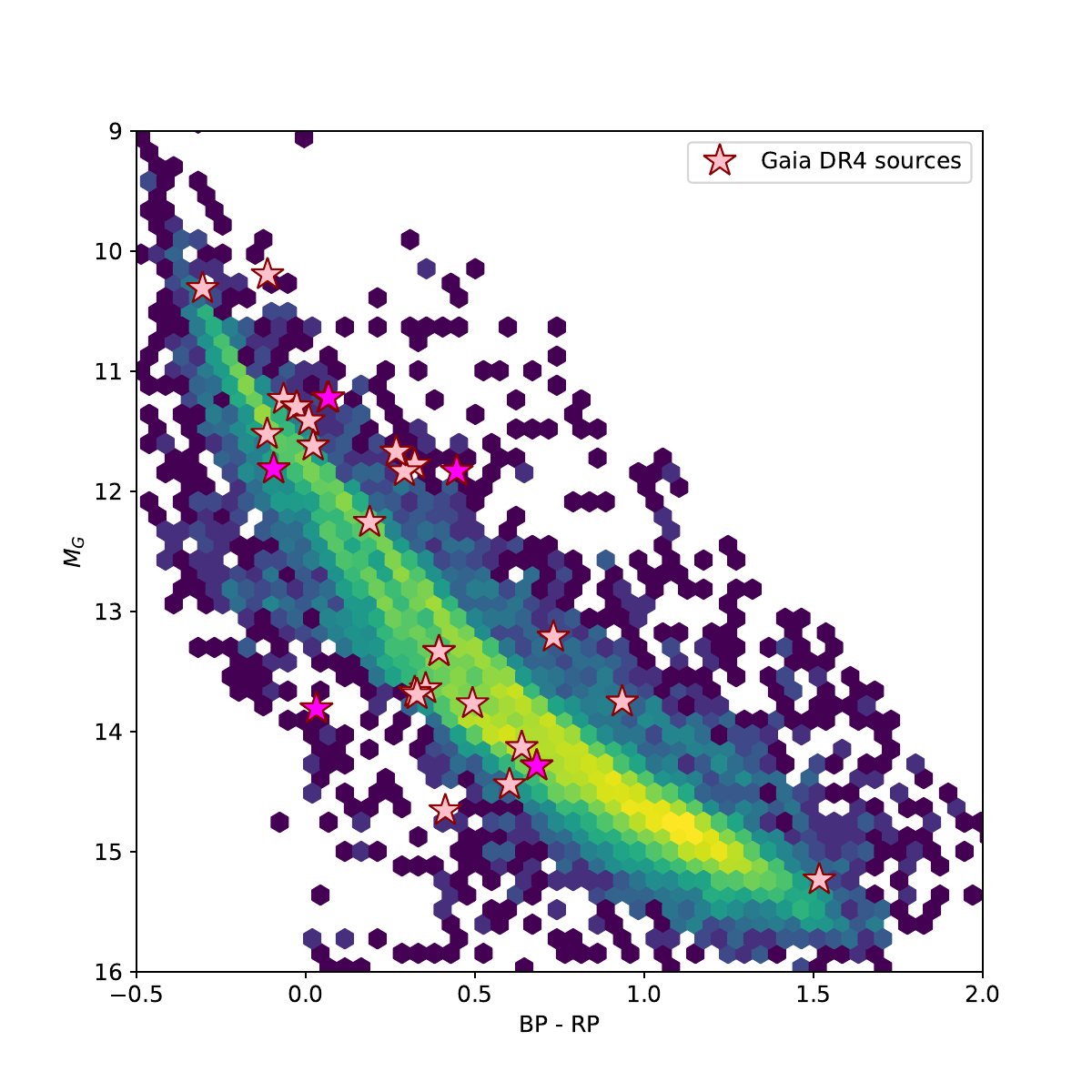}
    \caption{Positions of the  WD-NS/BH candidates from Gaia DR4 on top of the WD population in the colour-magnitude diagram. Magenta stars are the low-significance objects. Points above the main population indicate WDs with low masses, or alternatively binaries with significant flux contribution from both stars (and thus not NS/BH companions). The magenta stars are the lower significance systems. }
    \label{fig:HRD_candidates}
\end{figure}

\begin{table*}
\centering
\caption{Properties of the \wdns and \wdbh candidates. The properties of the primary WD have been fitted with DR4 data and the orbital properties come from the non-single star two-body orbit table while \A, the NS/BH mass and radial velocity amplitude are calculated by us. The three previously found \wdwd candidates are shown between square brackets and in italic below the corresponding source in DR4. The bottom part of the table are the lower significance objects. All quoted errors for M$_{WD,H}$, $T_{eff,H}$ and $\log g_H$ are formal errors, and therefore do not reflect uncertainties in the WD models.}
\label{tab:candidates}
 \tiny
 \setlength{\tabcolsep}{0.45em}
\begin{tabular}{rrrrrrrrrrrrrrrrrrrrr}
\hline
\multicolumn{1}{c}{id} &
\multicolumn{1}{c}{$M_{WD, H}$} &
\multicolumn{1}{c}{$T_{eff, H}$} &
\multicolumn{1}{c}{$\log g_H$} &
\multicolumn{1}{c}{$\varpi$} &
\multirow{ 2}{*}{ $\frac{\varpi}{\sigma(\varpi)}$} &
\multicolumn{1}{c}{$\alpha$} &
\multirow{ 2}{*}{ $\frac{\alpha}{\sigma(\alpha)}$} &
\multicolumn{1}{c}{$P$} &
\multirow{ 2}{*}{ $\frac{P}{\sigma(P)}$} &
\multicolumn{1}{c}{$e$} &
\multirow{ 2}{*}{ $\frac{e}{\sigma(e)}$} &
\multicolumn{1}{c}{$i$} &
\multirow{ 2}{*}{ $\frac{i}{\sigma(i)}$} &
\multicolumn{1}{c}{$\mathcal{A}_2$} &
\multicolumn{1}{c}{$\sigma(\mathcal{A}_2)$} &
\multicolumn{1}{c}{$G$} &
\multicolumn{1}{c}{BP--RP} &
\multicolumn{1}{c}{$M_{NS/BH}$} &
\multicolumn{1}{c}{$K1$} \\
\multicolumn{1}{c}{} & \multicolumn{1}{c}{(\msun)} & \multicolumn{1}{c}{(K)} & \multicolumn{1}{c}{(dex)} &
\multicolumn{1}{c}{(mas)} & \multicolumn{1}{c}{} &
\multicolumn{1}{c}{(mas)} & \multicolumn{1}{c}{} &
\multicolumn{1}{c}{(day)} & \multicolumn{1}{c}{} &
\multicolumn{1}{c}{} & \multicolumn{1}{c}{} &
\multicolumn{1}{c}{(deg)} & \multicolumn{1}{c}{} &
\multicolumn{1}{c}{} & \multicolumn{1}{c}{} &
\multicolumn{1}{c}{(mag)} & \multicolumn{1}{c}{(mag)} &
\multicolumn{1}{c}{(\msun)} & \multicolumn{1}{c}{(km/s)} \\
\hline
14 & $0.94\pm0.05$ & 6828 &8.54  & 8.1 & 24 & 12.2 & 31 & 1014.7 & 119 & 0.10 & 1.6 & 104.6 & 52 & 0.76 & 0.04 &19.9 & 0.60& $1.30\pm0.12$ & 15.7 \\
19 & $0.57\pm0.06$ & 14707 &7.93  & 3.1 & 10 & 4.1 & 19 & 680.9 & 134 & 0.09 & 1.1 & 16.7 & 1 & 0.88 & 0.10 &18.8 & --0.07& $1.38\pm0.30$ & 6.2 \\
52 & $0.33\pm0.01$ & 8325 &7.31  & 5.0 & 44 & 6.5 & 70 & 172.8 & 1340 & 0.03 & 1.3 & 160.2 & 38 & 2.15 & 0.06 &18.3 & 0.32& $10.50\pm0.80$ & 27.8 \\
53 & $0.67\pm0.01$ & 14812 &8.10  & 11.4 & 266 & 7.8 & 144 & 274.3 & 1951 & 0.03 & 2.4 & 66.3 & 209 & 0.82 & 0.01 &16.2 & --0.11& $1.29\pm0.02$ & 24.8 \\ 
(\textit{\bf 3} & \textit{0.72}$\pm$\textit{0.05} & \textit{14958} & \textit{8.17} & \textit{11.4} & \textit{126} & \textit{7.7} & \textit{67} & \textit{274.5} & \textit{409} & \textit{0.02} & \textit{0.8} & \textit{65.8} & \textit{74} & \textit{0.82} & \textit{0.01} & \textit{16.2} & $-$\textit{0.13} & \textit{1.32}$\pm$\textit{0.06} & \textit{24.5}) \\
57 & $0.52\pm0.06$ & 14067 &7.81  & 2.5 & 11 & 5.8 & 20 & 1519.5 & 63 & 0.35 & 3.9 & 71.5 & 28 & 0.88 & 0.09 &19.3 & --0.03& $1.36\pm0.28$ & 16.7 \\
60 & $0.49\pm0.04$ & 9023 &7.81  & 4.1 & 23 & 3.1 & 16 & 408.6 & 136 & 0.21 & 1.9 & 94.3 & 26 & 0.72 & 0.06 &19.2 & 0.19& $0.90\pm0.13$ & 21.2 \\
121 & -- & $<4500$ & --  & 10.3 & 19 & 18.5 & 31 & 951.4 & 110 & 0.12 & 1.9 & 74.6 & 31 & 0.95 & 0.06 &20.2 & 1.52& -- & -- \\
122 & $0.80\pm0.01$ & 7270 &8.32  & 11.9 & 143 & 19.0 & 180 & 920.8 & 732 & 0.06 & 6.3 & 65.6 & 201 & 0.86 & 0.01 &18.4 & 0.49& $1.49\pm0.03$ & 17.1 \\ 
(\textit{\bf 10} & $\mathit{0.61\pm0.11}$ & \textit{7121} & \textit{8.03} & \textit{12.1} & \textit{74} & \textit{19.6} & \textit{21} & \textit{935.1} & \textit{30} & \textit{0.04} & \textit{1.6} & \textit{66.4} & \textit{80} & \textit{0.87} & \textit{0.05} & \textit{18.4} & \textit{0.50} & $\mathit{1.37\pm0.17}$ & \textit{17.3}) \\
133 & $0.55\pm0.07$ & 14239 &7.92  & 3.1 & 15 & 4.8 & 22 & 1140.8 & 70 & 0.00 & -- & 141.7 & 26 & 0.73 & 0.06 &19.0 & 0.01& $0.97\pm0.15$ & 9.3 \\
172 & -- & -- & --  & 6.5 & 16 & 4.7 & 13 & 338.3 & 150 & 0.23 & 2.0 & 74.1 & 27 & 0.77 & 0.07 &19.3 & 0.39& -- & -- \\
178 & $0.80\pm0.07$ & 7552 &8.35  & 5.8 & 24 & 11.8 & 24 & 1607.7 & 24 & 0.27 & 3.9 & 115.6 & 52 & 0.75 & 0.05 &19.8 & 0.35& $1.19\pm0.13$ & 12.8 \\
213 & $0.40\pm0.03$ & 6191 &7.59  & 6.6 & 19 & 10.6 & 37 & 719.5 & 104 & 0.10 & 1.2 & 88.9 & 63 & 1.02 & 0.06 &19.1 & 0.73& $1.64\pm0.22$ & 24.4 \\
221 & $0.43\pm0.02$ & 11799 &7.63  & 2.9 & 21 & 4.9 & 34 & 1056.9 & 114 & 0.02 & 0.6 & 62.1 & 27 & 0.83 & 0.05 &18.9 & 0.06& $1.10\pm0.12$ & 15.3 \\
239 & $0.35\pm0.01$ & 5304 &7.44  & 8.8 & 42 & 11.6 & 45 & 818.7 & 175 & 0.06 & 1.3 & 90.2 & 77 & 0.77 & 0.03 &19.0 & 0.93& $0.88\pm0.05$ & 17.5 \\
244 & $0.89\pm0.06$ & 7953 &8.47  & 6.9 & 36 & 3.6 & 13 & 234.6 & 213 & 0.37 & 3.2 & 105.1 & 35 & 0.71 & 0.06 &19.5 & 0.32& $1.13\pm0.15$ & 25.4 \\
305 & $0.55\pm0.03$ & 24191 &7.83  & 3.0 & 29 & 8.0 & 20 & 2036.5 & 15 & 0.15 & 2.1 & 83.1 & 69 & 0.86 & 0.07 &18.0 & --0.30& $1.29\pm0.18$ & 14.5 \\
307 & $1.02\pm0.13$ & 7238 &8.76  & 7.5 & 16 & 4.5 & 11 & 286.3 & 124 & 0.11 & 1.0 & 36.8 & 3 & 0.70 & 0.08 &20.3 & 0.41& $1.20\pm0.22$ & 13.7 \\
343 & $0.55\pm0.17$ & 12436 &7.84  & 2.2 & 8 & 3.5 & 13 & 899.0 & 45 & 0.18 & 1.4 & 101.5 & 21 & 0.90 & 0.13 &19.9 & 0.02& $1.43\pm0.44$ & 19.9 \\
347 & $0.40\pm0.04$ & 8956 &7.51  & 3.2 & 17 & 3.4 & 17 & 584.8 & 100 & 0.16 & 1.5 & 114.6 & 29 & 0.78 & 0.07 &19.3 & 0.29& $0.97\pm0.16$ & 18.4 \\
353 & $1.00\pm0.02$ & 8875 &8.64  & 8.3 & 40 & 5.3 & 21 & 245.7 & 267 & 0.38 & 5.7 & 70.6 & 30 & 0.83 & 0.04 &19.1 & 0.33& $1.55\pm0.14$ & 28.7 \\
361 & $0.35\pm0.01$ & 8687 &7.36  & 5.8 & 80 & 8.5 & 121 & 929.3 & 464 & 0.00 & 0.3 & 91.5 & 219 & 0.78 & 0.01 &17.8 & 0.27& $0.90\pm0.03$ & 17.0 \\ 
(\textit{\bf 27} & \textit{0.30}$\pm$\textit{0.04} & \textit{9055} & \textit{7.25} & \textit{5.9} & \textit{54} & \textit{9.0} & \textit{41} & \textit{969.3} & \textit{38} & \textit{0.03} & \textit{1.0} & \textit{91.4} & \textit{138} & \textit{0.80} & \textit{0.03} & \textit{17.8} & \textit{0.25} & \textit{0.91}$\pm$\textit{0.07} & \textit{17.2}) \\
396 & $0.72\pm0.20$ & 6322 &8.24  & 6.3 & 15 & 11.3 & 22 & 1317.4 & 65 & 0.33 & 4.4 & 61.4 & 25 & 0.76 & 0.06 &20.1 & 0.64& $1.14\pm0.22$ & 13.6 \\
477 & $0.40\pm0.03$ & 17726 &7.39  & 2.8 & 25 & 3.1 & 26 & 566.9 & 190 & 0.08 & 1.2 & 120.9 & 37 & 0.83 & 0.05 &18.0 & --0.11& $1.07\pm0.12$ & 18.4 \\ \hline \hline
146 & $0.42\pm0.01$ & 11592 &7.59  & 4.3 & 43 & 1.2 & 10 & 85.0 & 559 & 0.32 & 2.2 & 40.5 & 5 & 0.74 & 0.08 &18.1 & 0.07& $0.88\pm0.17$ & 24.5 \\
162 & $0.43\pm0.05$ & 8448 &7.64  & 2.7 & 9 & 3.8 & 10 & 927.1 & 57 & 0.08 & 0.6 & 146.0 & 12 & 0.74 & 0.12 &19.6 & 0.45& $0.93\pm0.26$ & 9.3 \\
231 & $0.80\pm0.01$ & 14753 &8.31  & 6.6 & 73 & 16.7 & 7 & 2365.8 & 10 & 0.14 & 4.9 & 107.3 & 100 & 0.73 & 0.11 &17.7 & --0.09& $1.17\pm0.29$ & 11.5 \\
421 & $0.69\pm0.24$ & 9752 &8.27  & 4.8 & 8 & 11.8 & 10 & 1672.2 & 11 & 0.52 & 3.9 & 69.5 & 13 & 0.90 & 0.16 &20.4 & 0.03& $1.56\pm0.54$ & 17.8 \\
480 & $0.75\pm0.05$ & 6156 &8.25  & 7.7 & 19 & 5.3 & 7 & 272.3 & 161 & 0.38 & 1.8 & 86.6 & 17 & 0.83 & 0.13 &19.9 & 0.68& $1.41\pm0.37$ & 29.8 \\
\hline
\end{tabular}
\end{table*}

\subsection{Fitting the masses of the visual primaries}\label{sec:WDfit}

We fit absolute-flux-calibrated photometry of all Table~\ref{tab:candidates} sources with the WD-BASS code \citep{Munday2024}. Since around 80\% of WDs in a magnitude-limited survey have a hydrogen-rich envelope \citep[e.g.][]{Vincent2024, Swan2026}, and broadband photometry alone has a resolution too low to accurately reveal spectral types, we fit all WDs with 3D DA spectral grids \citep{Tremblay2013, Tremblay2015} including non-local thermodynamic equilibrium corrections \citep{Kilic2021}\footnote{Our targets that have astrometric detections are all relatively faint with $G>18$, so Gaia XP spectroscopy is of low-signal-to-noise and not used. We encourage identification spectra of the Table~\ref{tab:candidates} WDs to be taken for a reliable spectral type deduction, and thus more reliable masses.}. BP-band, RP-band, and $G$-band photometry from Gaia DR4 was used for all sources, with the small BP- and $G$-band magnitude corrections stated in \citet{GaiaDR4} applied. When possible, photometry from the following sources was utilised: Pan-STARRS DR2 \citep{Magnier2020}, the Sloan Digital Sky Survey \citep{SDSSdr16}, GALEX \citep{Martin2005}, S-PLUS DR5 \citep{ViniciusRodriguesdeLima2026} and the VLT Survey Telescope ATLAS DR4 \citep{Shanks2015}. The V-band extinction stated in \citet{GentileFusillo2021} was used to redden synthetic models with a constant $R_V=3.1$. Lastly, the WD radius was interpolated for a trial effective temperature and surface gravity using the evolutionary sequences of \citet{Althaus2013, Istrate2016, Bedard2020} for helium-core and carbon-oxygen core DA WDs. A best-fitting atmospheric solution was searched for by varying the temperature and surface gravity of the star and the parallax of the source (distance = 1/parallax), where the zero-point corrected parallax and parallax error in Gaia DR4 was included as a Gaussian prior.

We obtain solutions that we consider reliable in all cases, except:
\begin{itemize}
\item id 121 (Gaia DR4 3431656505612377856): Recognisable by its very faint and red location on the HR diagram in Fig.~\ref{fig:HRD_candidates}, this source is very cool along the WD cooling sequence and could be the oldest WD in our full sample. We choose to state that the effective temperature of this system is $<4500$\,K in Table~\ref{tab:candidates} because any estimate on the mass of the source would be unreliable and misleading, and depends on the prescription of collision-induced absorption \citep[see also][]{Elms2022}. Infra-red spectroscopy or photometry of this source is encouraged to settle the WD atmospheric parameters and therefore the companion mass effectively \citep{Blouin2024}.
\item id 162 (Gaia DR4 3043145893001697024): Our fit to Pan-STARRS $gri$ photometry and Gaia G, BP, RP photometry returns two local minima, both with $T_{eff}=8450$\,K and surface gravities around $\log(g)=7.65$\,dex (0.41\,M$_\odot$) and 7.3\,dex (0.33\,M$_\odot$), with $7.6$\,dex preferred. In either case, the WD has a helium core and therefore has formed with a binary mass transfer history.
\item id 172 (Gaia DR4 904448889095016704): This source has unreliable photometry in such a way that we can not determine which of the photometric data points are outliers to disregard. We choose not to present any fit information of the source for this reason.
\item id 421 (Gaia DR4 6480059498710590208): Gaia and S-PLUS photometry of this source has large errors in all bands besides Gaia~$G$ (0.1--0.2\,mag in broadband photometry, 0.3--0.4\,mag in narrow-band S-PLUS photometry), owing to its $G=20.5$\,mag faintness. There is little convergence on the surface gravity as it is largely degenerate with the effective temperature for the large error bar measurements, acting as a scaling factor between the model and observations with the interpolated radius. This creates large mass errors, and the definitive finding from fitting the system is that the temperature is below 15\,000\,K. Given that the source lies far below the WD sequence, indicating that the bright component has a high WD mass, follow-up spectroscopy is highly encouraged. For the best-fitted solution of a $0.69$~M$_\odot$ WD, the dark component mass is $1.56$\,M$_\odot$, pushing into neutron star territory.
\end{itemize}
In general the masses we obtain are consistent with those from \citet{GentileFusillo2021}, but with smaller errors, while the most massive WD tend to have somewhat lower masses. In the Appendix we plot the new masses as function of the old masses.

\subsection{WD + BH candidate (Gaia~BH21)}\label{sec:WDBHcandidates}

We report one system that is a clear WD+BH candidate (id 52; Gaia DR4 4967649197068254080) that falls in the \wdbh region in Fig.~\ref{fig:A_BPRP}, which was also reported by the Gaia Collaboration \citep{GaiaDR4_BH} as Gaia BH21. At a derived BH mass of $10.45\pm0.81$ M$_{\odot}$, an almost circular orbit and a period of 172 days, it is very likely a post-mass-transfer system. The low WD mass ($0.33\pm0.01$ M$_\odot$) implies a low-mass progenitor ($<2$--$3$ \msun), whose evolution was cut-short, most likely in a Case B mass-tranfer phase before the low-mass star reached the tip of the Red Giant Branch. The system has ended mass transfer very close to the parameters expected for a system with a 1-2 \msun donor that, as a low-mass X-ray binary, transfered mass stably to the BH above the bifurcation period, like the observed millisecond radio pulsars \citep[e.g.][see Fig.~\ref{fig:P_WDmass}]{2026ApJ..1009...74Z}. This relations holds for low-mass giants, where the radius is tightly correlated with their core mass \citep[see][]{1999A&A...350..928T,2011ApJ...732...70L,2025A&A...700A.219N}

The massive BH mass also implies a rather extreme initial mass-ratio $q= M_1/M_2  > 10$ .

\subsection{WD + NS candidates}\label{sec:WDNScandidates}

\begin{figure}
    \centering
    \includegraphics[width=\columnwidth]{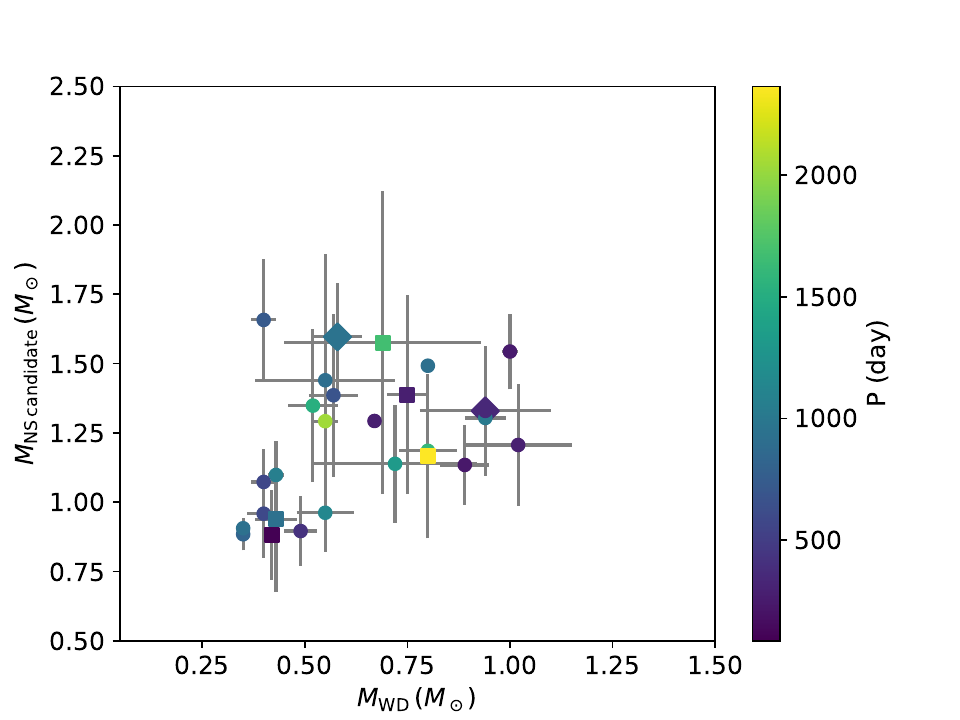}
    \caption{Calculated WD masses versus the inferred NS candidate mass. The colours of the points indicate the orbital period. The low-significance sources are shown with squares and the unreliable WD masses with diamonds. }
    \label{fig:WDmass_NSmass}
\end{figure}

The \wdns systems fall in the region where models predicted them to in Fig.~\ref{fig:A_BPRP}, tending slightly towards lower \A values, perhaps indicating lower NS masses (or massive WD companions) in particular for the ``OrbitalAlternative'' systems. However, for the ``Orbital'' systems with significance above 10, there is a good separation between the \wdns candidates and the \wdwd systems, especially at higher BP--RP. There are two \wdns candidates (one from the OrbitalAlternative catalog) that have rather red BP--RP colours. They do not occur in the simulation, that randomly draws WD primaries from the Gaia DR3 WD catalog, which hardly has such red objects. These systems warrant further study as their WD primaries are either extremely old (as a WD) or intrinsically reddened. 

In Fig.~\ref{fig:WDmass_NSmass} we plot the WD masses versus the NS candidate masses. In all subsequent plots the systems with lower \texttt{significance} in the orbital solution are indicated with a square symbol, the two objects with unreliable WD masses with diamonds. In Fig.~\ref{fig:WDmass_NSmass}, there is some indication that there are two groupings of points: a clump in the lower left that we interpret as more likely to be double WDs, and a group at the top right that we identify as the most promising \wdns binaries. In the latter, the inferred high masses of some of the WD companions at M$_{\rm WD} >$ 0.8 M${\rm \odot}$ stand out. These tend to have orbital periods that are on the shorter side of the sample. 

The best \wdns candidates are the objects with ids 14, 19, 53 \citep[our DR3 candidate id3 from][]{ACMF}, 57, 122 \citep[our DR3 candidate id10 from][]{ACMF}, 178, 213, 244, 305, 307, 343, 353 and 396. From the systems with \texttt{significance} between 7 and 10 objects, ids 231, 421 and 480 are good candidates. From the two objects with poor WD fits, 121 has a \A of 0.95 making it a good candidate. We thus conclude that there are 17 good candidates in total.

\begin{figure}
    \centering
    \includegraphics[width=\columnwidth]{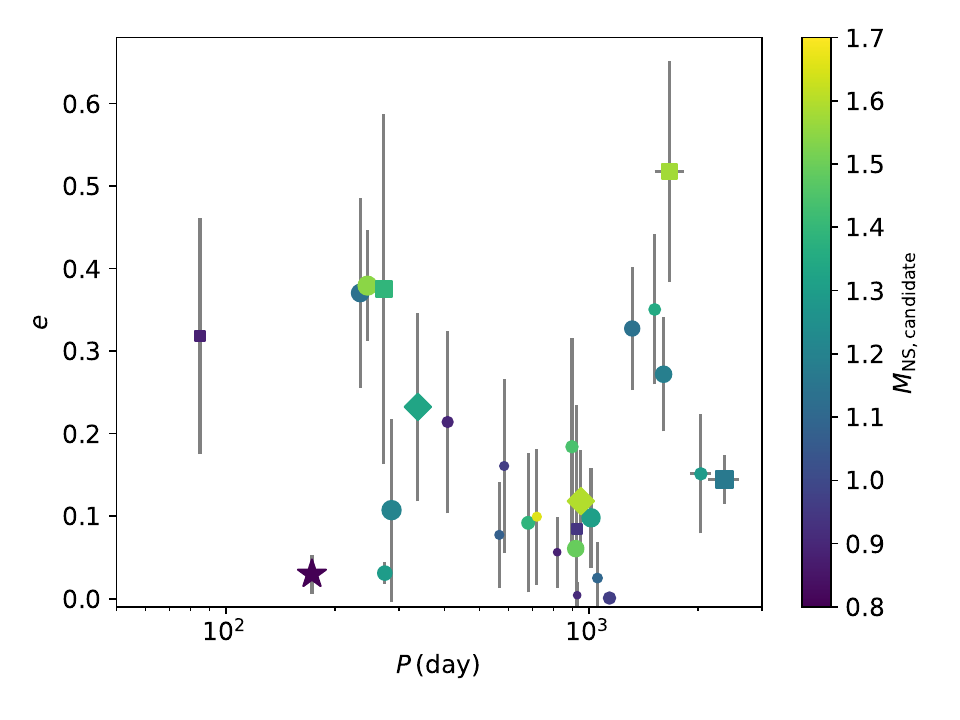}
    \caption{Period -- eccentricity of the candidates.  The colours of the symbols indicate the NS candidate mass, while the size of the symbols scales with WD mass. The \wdbh candidate is indicated with the star symbol, the low-significance sources with squares and the unreliable WD masses with diamonds.}
    \label{fig:P_e}
\end{figure}

In Fig.~\ref{fig:P_e} we show the sources in the period -- eccentricity plane, while indicating the inferred dark companion mass with the colour and the WD mass with the size of the symbols.  The orbital periods range from 85 days to almost 2400 days and about half of the systems seem to have significant eccentricity, although the error bars on eccentricity are large. The strongest evidence for eccentric orbits is at large periods.

\begin{figure}
    \centering
    \includegraphics[width=\columnwidth]{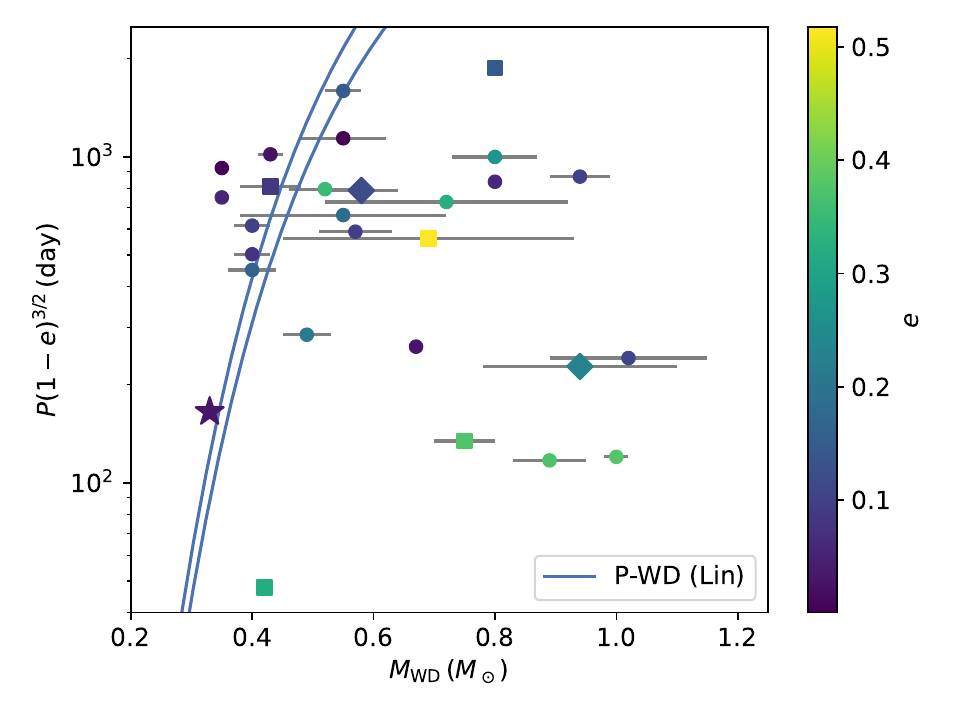}
    \caption{WD masses and periods (corrected for eccentricity) compared to the outcome of stable mass transfer \citep[lines, as fitted in][]{2025A&A...700A.219N}. The \wdbh (star symbol) falls close to the lines, and the WD mass of 0.37 \msun as given in \citet{GaiaDR4_BH} would move it to the other side of the lines. }
    \label{fig:P_WDmass}
\end{figure}

While the \wdbh system fits quite well with the expected properties after stable mass transfer (Fig.~\ref{fig:P_WDmass}), the \wdns typically do not, although this may be possible for the lower WD masses, if the uncertainties are larger than those that follow from the fits. These low-mass WD generally also have more circular orbits (darker points in Fig.~\ref{fig:P_WDmass}).

\section{Summary and conclusions}
\label{sec:conclusions}

Data from the Gaia mission in its fourth data release show that the detection of WD + NS/BH systems through the \emph{Astrometric Companion Mass Function} (ACMF), as outlined in \cite{ACMF}, is a tool to unveil hidden populations of (non-pulsar-emitting) NS+WD systems, and WD+BH systems, which, until now, were a missing population of compact remnant binaries. The first-discovered WD+BH system confirms it as a future state of systems found earlier in Gaia data consisting of a BH and a main-sequence companion. The current search is limited to a volume of 500 pc around the Sun in which also the (old, cold) WD population in Gaia is no longer complete. It is therefore difficult to draw concrete conclusions on the population of such systems within a representative sample. Regarding the prediction given in \cite{ACMF} the resulting number of \wdbh appears on the low side, with only 2, including the system found by \cite{2026arXiv261205617E}. Interestingly, the number of BH+WD in DR4 is so far not outnumbering the number of NS+WD, as was predicted based on the SeBa models in \cite{ACMF}. Further investigation of the total sample will be needed to understand the reality of this dichotomy.

\section*{acknowledgments}
We thank the Gaia Data Processing and Analysis Consortium (DPAC) for their excellent work. We note that id 213 was independently identified by amateur astronomer Naman Ajmera.

PJG is partly supported by NRF SARChI Grant 111692.
This work has made use of data from the European Space Agency (ESA) mission {\it Gaia} (\url{https://www.cosmos.esa.int/gaia}), processed by the {\it Gaia} Data Processing and Analysis Consortium (DPAC, \url{https://www.cosmos.esa.int/web/gaia/dpac/consortium}). Funding for the DPAC has been provided by national institutions, in particular the institutions participating in the {\it Gaia} Multilateral Agreement. 

\bibliography{ACMF}

\begin{thebibliography}{}
\makeatletter
\relax
\def\mn@urlcharsother{\let\do\@makeother \do\$\do\&\do\#\do\^\do\_\do\%\do\~}
\def\mn@doi{\begingroup\mn@urlcharsother \@ifnextchar [ {\mn@doi@} {\mn@doi@[]}}
\def\mn@doi@[#1]#2{\def\@tempa{#1}\ifx\@tempa\@empty \href {http://dx.doi.org/#2} {doi:#2}\else \href {http://dx.doi.org/#2} {#1}\fi \endgroup}
\def\mn@eprint#1#2{\mn@eprint@#1:#2::\@nil}
\def\mn@eprint@arXiv#1{\href {http://arxiv.org/abs/#1} {{\tt arXiv:#1}}}
\def\mn@eprint@dblp#1{\href {http://dblp.uni-trier.de/rec/bibtex/#1.xml} {dblp:#1}}
\def\mn@eprint@#1:#2:#3:#4\@nil{\def\@tempa {#1}\def\@tempb {#2}\def\@tempc {#3}\ifx \@tempc \@empty \let \@tempc \@tempb \let \@tempb \@tempa \fi \ifx \@tempb \@empty \def\@tempb {arXiv}\fi \@ifundefined {mn@eprint@\@tempb}{\@tempb:\@tempc}{\expandafter \expandafter \csname mn@eprint@\@tempb\endcsname \expandafter{\@tempc}}}

\bibitem[\protect\citeauthoryear{{Ahumada} et~al.,}{{Ahumada} et~al.}{2020}]{SDSSdr16}
{Ahumada} R.,  et~al., 2020, \mn@doi [\apjs] {10.3847/1538-4365/ab929e}, \href {https://ui.adsabs.harvard.edu/abs/2020ApJS..249....3A} {249, 3}

\bibitem[\protect\citeauthoryear{{Althaus}, {Miller Bertolami}  \& {C{\'o}rsico}}{{Althaus} et~al.}{2013}]{Althaus2013}
{Althaus} L.~G.,  {Miller Bertolami} M.~M.,   {C{\'o}rsico} A.~H.,  2013, \mn@doi [\aap] {10.1051/0004-6361/201321868}, \href {https://ui.adsabs.harvard.edu/abs/2013A&A...557A..19A} {557, A19}

\bibitem[\protect\citeauthoryear{{B{\'e}dard}, {Bergeron}, {Brassard}  \& {Fontaine}}{{B{\'e}dard} et~al.}{2020}]{Bedard2020}
{B{\'e}dard} A.,  {Bergeron} P.,  {Brassard} P.,   {Fontaine} G.,  2020, \mn@doi [\apj] {10.3847/1538-4357/abafbe}, \href {https://ui.adsabs.harvard.edu/abs/2020ApJ...901...93B} {901, 93}

\bibitem[\protect\citeauthoryear{{Blouin}, {Kilic}, {Albert}, {Azartash-Namin}  \& {Dufour}}{{Blouin} et~al.}{2024}]{Blouin2024}
{Blouin} S.,  {Kilic} M.,  {Albert} L.,  {Azartash-Namin} B.,   {Dufour} P.,  2024, \mn@doi [\apj] {10.3847/1538-4357/ad863b}, \href {https://scixplorer.org/abs/2024ApJ...976..218B} {976, 218}

\bibitem[\protect\citeauthoryear{El-Badry}{El-Badry}{2024}]{ELBADRY2024101694}
El-Badry K.,  2024, \mn@doi [New Astronomy Reviews] {https://doi.org/10.1016/j.newar.2024.101694}, 98, 101694

\bibitem[\protect\citeauthoryear{{El-Badry}}{{El-Badry}}{2026}]{2026arXiv261205617E}
{El-Badry} K.,  2026, \mn@doi [arXiv e-prints] {10.48550/arXiv.2612.05617}, \href {https://scixplorer.org/abs/2026arXiv261205617E} {p. arXiv:2612.05617}

\bibitem[\protect\citeauthoryear{{El-Badry} et~al.,}{{El-Badry} et~al.}{2024}]{2024OJAp....7E..58E}
{El-Badry} K.,  et~al., 2024, \mn@doi [The Open Journal of Astrophysics] {10.33232/001c.121261}, \href {https://ui.adsabs.harvard.edu/abs/2024OJAp....7E..58E} {7, 58}

\bibitem[\protect\citeauthoryear{{Elms}, {Tremblay}, {G{\"a}nsicke}, {Koester}, {Hollands}, {Gentile Fusillo}, {Cunningham}  \& {Apps}}{{Elms} et~al.}{2022}]{Elms2022}
{Elms} A.~K.,  {Tremblay} P.-E.,  {G{\"a}nsicke} B.~T.,  {Koester} D.,  {Hollands} M.~A.,  {Gentile Fusillo} N.~P.,  {Cunningham} T.,   {Apps} K.,  2022, \mn@doi [\mnras] {10.1093/mnras/stac2908}, \href {https://scixplorer.org/abs/2022MNRAS.517.4557E} {517, 4557}

\bibitem[\protect\citeauthoryear{{Gaia Collaboration} \& et al.}{{Gaia Collaboration} \& et~al.}{2026c}]{GaiaDR4_binaries}
{Gaia Collaboration} et al. 2026c, \mn@doi [arXiv:2612.04623] {10.48550/arXiv.2612.04623}

\bibitem[\protect\citeauthoryear{{Gaia Collaboration} \& et al.}{{Gaia Collaboration} \& et~al.}{2026b}]{GaiaDR4}
{Gaia Collaboration} et al. 2026b, \mn@doi [arXiv:2612.06191] {10.48550/arXiv.2612.06191}

\bibitem[\protect\citeauthoryear{{Gaia Collaboration} \& et al.}{{Gaia Collaboration} \& et~al.}{2026a}]{GaiaDR4_BH}
{Gaia Collaboration} et al. 2026a, \mn@doi [arXiv:2612.04279] {10.1051/0004-6361/202662927}

\bibitem[\protect\citeauthoryear{{Gaia Collaboration} et~al.,}{{Gaia Collaboration} et~al.}{2016}]{2016A&A...595A...1G}
{Gaia Collaboration} et~al., 2016, \mn@doi [\aap] {10.1051/0004-6361/201629272}, \href {https://scixplorer.org/abs/2016A&A...595A...1G} {595, A1}

\bibitem[\protect\citeauthoryear{{Gaia Collaboration} et~al.,}{{Gaia Collaboration} et~al.}{2024}]{2024A&A...686L...2G}
{Gaia Collaboration} et~al., 2024, \mn@doi [\aap] {10.1051/0004-6361/202449763}, \href {https://ui.adsabs.harvard.edu/abs/2024A&A...686L...2G} {686, L2}

\bibitem[\protect\citeauthoryear{{Gentile Fusillo} et~al.,}{{Gentile Fusillo} et~al.}{2021}]{GentileFusillo2021}
{Gentile Fusillo} N.~P.,  et~al., 2021, \mn@doi [\mnras] {10.1093/mnras/stab2672}, \href {https://scixplorer.org/abs/2021MNRAS.508.3877G} {508, 3877}

\bibitem[\protect\citeauthoryear{{Istrate}, {Marchant}, {Tauris}, {Langer}, {Stancliffe}  \& {Grassitelli}}{{Istrate} et~al.}{2016}]{Istrate2016}
{Istrate} A.~G.,  {Marchant} P.,  {Tauris} T.~M.,  {Langer} N.,  {Stancliffe} R.~J.,   {Grassitelli} L.,  2016, \mn@doi [\aap] {10.1051/0004-6361/201628874}, \href {https://ui.adsabs.harvard.edu/abs/2016A&A...595A..35I} {595, A35}

\bibitem[\protect\citeauthoryear{{Kilic}, {B{\'e}dard}  \& {Bergeron}}{{Kilic} et~al.}{2021}]{Kilic2021}
{Kilic} M.,  {B{\'e}dard} A.,   {Bergeron} P.,  2021, \mn@doi [\mnras] {10.1093/mnras/stab439}, \href {https://ui.adsabs.harvard.edu/abs/2021MNRAS.502.4972K} {502, 4972}

\bibitem[\protect\citeauthoryear{{Lin}, {Rappaport}, {Podsiadlowski}, {Nelson}, {Paxton}  \& {Todorov}}{{Lin} et~al.}{2011}]{2011ApJ...732...70L}
{Lin} J.,  {Rappaport} S.,  {Podsiadlowski} P.,  {Nelson} L.,  {Paxton} B.,   {Todorov} P.,  2011, \mn@doi [\apj] {10.1088/0004-637X/732/2/70}, \href {https://ui.adsabs.harvard.edu/abs/2011ApJ...732...70L} {732, 70}

\bibitem[\protect\citeauthoryear{{Magnier} et~al.,}{{Magnier} et~al.}{2020}]{Magnier2020}
{Magnier} E.~A.,  et~al., 2020, \mn@doi [\apjs] {10.3847/1538-4365/abb82a}, \href {https://scixplorer.org/abs/2020ApJS..251....6M} {251, 6}

\bibitem[\protect\citeauthoryear{{Martin} et~al.,}{{Martin} et~al.}{2005}]{Martin2005}
{Martin} D.~C.,  et~al., 2005, \mn@doi [\apjl] {10.1086/426387}, \href {https://scixplorer.org/abs/2005ApJ...619L...1M} {619, L1}

\bibitem[\protect\citeauthoryear{{Munday} et~al.,}{{Munday} et~al.}{2024}]{Munday2024}
{Munday} J.,  et~al., 2024, \mn@doi [\mnras] {10.1093/mnras/stae1645}, \href {https://scixplorer.org/abs/2024MNRAS.532.2534M} {532, 2534}

\bibitem[\protect\citeauthoryear{{Nelemans}, {Preece}, {Temmink}, {Munday}  \& {Pols}}{{Nelemans} et~al.}{2025}]{2025A&A...700A.219N}
{Nelemans} G.,  {Preece} H.,  {Temmink} K.,  {Munday} J.,   {Pols} O.,  2025, \mn@doi [\aap] {10.1051/0004-6361/202555129}, \href {https://ui.adsabs.harvard.edu/abs/2025A&A...700A.219N} {700, A219}

\bibitem[\protect\citeauthoryear{{Nelemans}, {Groot}, {Brown}, {Munday}, {Jones}  \& {Sowicka}}{{Nelemans} et~al.}{2026}]{ACMF}
{Nelemans} G.,  {Groot} P.,  {Brown} A.~G.,  {Munday} J.,  {Jones} D.,   {Sowicka} P.,  2026, \mn@doi [arXiv:2611.36976] {10.48550/arXiv.2611.36976}

\bibitem[\protect\citeauthoryear{{Shahaf}, {Mazeh}, {Faigler}  \& {Holl}}{{Shahaf} et~al.}{2019}]{2019MNRAS.487.5610S}
{Shahaf} S.,  {Mazeh} T.,  {Faigler} S.,   {Holl} B.,  2019, \mn@doi [\mnras] {10.1093/mnras/stz1636}, \href {https://ui.adsabs.harvard.edu/abs/2019MNRAS.487.5610S} {487, 5610}

\bibitem[\protect\citeauthoryear{{Shahaf}, {Bashi}, {Mazeh}, {Faigler}, {Arenou}, {El-Badry}  \& {Rix}}{{Shahaf} et~al.}{2023}]{2023MNRAS.518.2991S}
{Shahaf} S.,  {Bashi} D.,  {Mazeh} T.,  {Faigler} S.,  {Arenou} F.,  {El-Badry} K.,   {Rix} H.~W.,  2023, \mn@doi [\mnras] {10.1093/mnras/stac3290}, \href {https://ui.adsabs.harvard.edu/abs/2023MNRAS.518.2991S} {518, 2991}

\bibitem[\protect\citeauthoryear{{Shahaf}, {Hallakoun}, {Mazeh}, {Ben-Ami}, {Rekhi}, {El-Badry}  \& {Toonen}}{{Shahaf} et~al.}{2024}]{2024MNRAS.529.3729S}
{Shahaf} S.,  {Hallakoun} N.,  {Mazeh} T.,  {Ben-Ami} S.,  {Rekhi} P.,  {El-Badry} K.,   {Toonen} S.,  2024, \mn@doi [\mnras] {10.1093/mnras/stae773}, \href {https://ui.adsabs.harvard.edu/abs/2024MNRAS.529.3729S} {529, 3729}

\bibitem[\protect\citeauthoryear{{Shanks} et~al.,}{{Shanks} et~al.}{2015}]{Shanks2015}
{Shanks} T.,  et~al., 2015, \mn@doi [\mnras] {10.1093/mnras/stv1130}, \href {https://scixplorer.org/abs/2015MNRAS.451.4238S} {451, 4238}

\bibitem[\protect\citeauthoryear{{Simon} et~al.,}{{Simon} et~al.}{2026}]{2026ApJ..1007..160S}
{Simon} J.~D.,  et~al., 2026, \mn@doi [\apj] {10.3847/1538-4357/ae7e8a}, \href {https://ui.adsabs.harvard.edu/abs/2026ApJ..1007..160S} {1007, 160}

\bibitem[\protect\citeauthoryear{{Swan} et~al.,}{{Swan} et~al.}{2026}]{Swan2026}
{Swan} A.,  et~al., 2026, \mn@doi [\mnras] {10.1093/mnras/stag1701}, \href {https://scixplorer.org/abs/2026MNRAS.tmp.1582S} {}

\bibitem[\protect\citeauthoryear{{Tauris} \& {Savonije}}{{Tauris} \& {Savonije}}{1999}]{1999A&A...350..928T}
{Tauris} T.~M.,  {Savonije} G.~J.,  1999, \mn@doi [\aap] {10.48550/arXiv.astro-ph/9909147}, \href {https://ui.adsabs.harvard.edu/abs/1999A&A...350..928T} {350, 928}

\bibitem[\protect\citeauthoryear{{Tremblay}, {Ludwig}, {Steffen}  \& {Freytag}}{{Tremblay} et~al.}{2013}]{Tremblay2013}
{Tremblay} P.~E.,  {Ludwig} H.~G.,  {Steffen} M.,   {Freytag} B.,  2013, \mn@doi [\aap] {10.1051/0004-6361/201220813}, \href {https://ui.adsabs.harvard.edu/abs/2013A&A...552A..13T} {552, A13}

\bibitem[\protect\citeauthoryear{{Tremblay}, {Gianninas}, {Kilic}, {Ludwig}, {Steffen}, {Freytag}  \& {Hermes}}{{Tremblay} et~al.}{2015}]{Tremblay2015}
{Tremblay} P.~E.,  {Gianninas} A.,  {Kilic} M.,  {Ludwig} H.~G.,  {Steffen} M.,  {Freytag} B.,   {Hermes} J.~J.,  2015, \mn@doi [\apj] {10.1088/0004-637X/809/2/148}, \href {https://ui.adsabs.harvard.edu/abs/2015ApJ...809..148T} {809, 148}

\bibitem[\protect\citeauthoryear{{Vincent}, {Barstow}, {Jordan}, {Mander}, {Bergeron}  \& {Dufour}}{{Vincent} et~al.}{2024}]{Vincent2024}
{Vincent} O.,  {Barstow} M.~A.,  {Jordan} S.,  {Mander} C.,  {Bergeron} P.,   {Dufour} P.,  2024, \mn@doi [\aap] {10.1051/0004-6361/202347694}, \href {https://scixplorer.org/abs/2024A&A...682A...5V} {682, A5}

\bibitem[\protect\citeauthoryear{{Vinicius Rodrigues de Lima} et~al.,}{{Vinicius Rodrigues de Lima} et~al.}{2026}]{ViniciusRodriguesdeLima2026}
{Vinicius Rodrigues de Lima} E.,  et~al., 2026, \mn@doi [\apj] {10.3847/1538-4357/ae8d1f}, \href {https://scixplorer.org/abs/2026ApJ..1007..167V} {1007, 167}

\bibitem[\protect\citeauthoryear{{Zheng} et~al.,}{{Zheng} et~al.}{2026}]{2026ApJ..1009...74Z}
{Zheng} R.,  et~al., 2026, \mn@doi [\apj] {10.3847/1538-4357/ae9d74}, \href {https://scixplorer.org/abs/2026ApJ..1009...74Z} {1009, 74}

\makeatother
\end{thebibliography}
\bibliographystyle{mnras}

\FloatBarrier
\clearpage

\onecolumngrid

\appendix

\section{Further information on the candidates}\label{sec:AppendixA}

\begin{table*}[h!]
\centering
\renewcommand\thetable{A.1} 
\caption{Names, ids and positions of all the "Orbital" candidate \wdbh, \wdns from Gaia DR4}
\label{tab:more_information}
 \tiny
\begin{tabular}{llrrrrr}
\hline
id & Name& source\_id & RA & $\Delta$ RA & DEC & $\Delta$ DEC \\
 &  & & (deg) & (mas) & (deg) & (mas) \\
\hline
14 & WDJ002434.69+041311.50  & 2548947538376055808  &6.144867 & 1.129272 & 4.220322 & 0.413114 \\
19 & WDJ004025.89+305718.20  & 2858635674218727552  &10.107721 & 0.576239 & 30.954918 & 0.735646 \\
52 & WDJ020835.48-372232.67  & 4967649197068254080  &32.148160 & 0.214650 & --37.375847 & 0.224486 \\
53 & WDJ020915.51+380425.92  & 332248057157474176  &32.314604 & 0.151163 & 38.073705 & 0.076723 \\
57 & WDJ021959.94+034237.27  & 2514890646742095872  &34.999690 & 0.849424 & 3.710270 & 0.346926 \\
60 & WDJ023108.93-634609.34  & 4700190279192315520  &37.787381 & 0.566605 & --63.769151 & 0.157678 \\
121 & -- & 3431656505612377856  &90.147366 & 0.997164 & 29.248578 & 1.418177 \\
122 & WDJ060042.75-293041.36  & 2909342818326298112  &90.177935 & 0.131840 & --29.511671 & 0.283465 \\
133 & WDJ062716.80+042434.55  & 3131252091902025856  &96.819994 & 0.158493 & 4.409559 & 0.123785 \\
146 & WDJ065911.55+623902.35  & 1099393086678887680  &104.798049 & 0.182440 & 62.650622 & 0.303563 \\
162 & WDJ075526.83-065359.18  & 3043145893001697024  &118.861791 & 0.774480 & --6.899864 & 0.854553 \\
172 & WDJ081902.05+355935.11  & 904448889095016704  &124.758273 & 1.023906 & 35.992909 & 0.389225 \\
178 & WDJ083938.29-525145.90  & 5318560124080300544  &129.909067 & 0.572361 & --52.862519 & 0.939737 \\
213 & WDJ103912.88+173913.08  & 3985781052856829440  &159.804039 & 1.237591 & 17.653766 & 0.349098 \\
221 & WDJ110134.70-401502.48  & 5390582185849093248  &165.394589 & 0.261795 & --40.250723 & 0.256065 \\
231 & WDJ113841.85-241423.43  & 3539865659716746240  &174.674227 & 0.416019 & --24.239848 & 0.248117 \\
239 & WDJ121754.98+040321.35  & 3893966162580541184  &184.478859 & 0.629845 & 4.055618 & 0.462958 \\
244 & WDJ122903.78-555557.40  & 6072725418843217664  &187.265042 & 0.391190 & --55.932604 & 0.484045 \\
305 & WDJ161239.12+091548.77  & 4453059858143432960  &243.162910 & 0.104264 & 9.263529 & 0.503666 \\
307 & WDJ161520.88-641426.62  & 5828832612883219200  &243.836838 & 0.849911 & --64.240674 & 0.942361 \\
343 & WDJ180709.40-702543.32  & 6432302833928230912  &271.789139 & 0.626224 & --70.428741 & 0.438012 \\
347 & WDJ181519.65+302306.75  & 4590223899350200064  &273.831716 & 0.531903 & 30.385088 & 0.300394 \\
353 & WDJ183527.59+100717.01  & 4480561186576873856  &278.864993 & 0.402324 & 10.121477 & 0.461242 \\
361 & WDJ185807.80-701322.31  & 6421088124566374912  &284.532479 & 0.145343 & --70.223147 & 0.140709 \\
396 & WDJ202107.06-404225.35  & 6680502220800907904  &305.279493 & 1.157558 & --40.707354 & 0.953913 \\
421 & WDJ210552.18-471822.94  & 6480059498710590208  &316.467866 & 1.580416 & --47.306555 & 1.409631 \\
477 & WDJ234817.90+164717.14  & 2771962413847257728  &357.074451 & 0.301415 & 16.788113 & 0.211854 \\
480 & WDJ235717.94+394738.61  & 2882030708973014016  &359.325047 & 1.981722 & 39.793961 & 0.401223 \\
\hline
\end{tabular}
\end{table*}

\begin{table*}[h!]
    \centering
    \renewcommand\thetable{A.2} 
\caption{ids and orbital properties including \A for the "OrbitalAlternative" \wdns candidates from Gaia DR4.  Solutions that also have an "Orbital" solution are indicated in the first column with reference to the corresponding id in Table~\ref{tab:candidates} and Table~\ref{tab:more_information}}
\label{tab:OrbitalAlternative}
 \tiny
\begin{tabular}{llrrrrrrrrrrrrrr}
\hline
id & source\_id &
\multicolumn{1}{c}{$\varpi$} &
\multirow{ 2}{*}{ $\frac{\varpi}{\sigma(\varpi)}$} &
\multicolumn{1}{c}{$\alpha$} &
\multirow{ 2}{*}{ $\frac{\alpha}{\sigma(\alpha)}$} &
\multicolumn{1}{c}{$P$} &
\multirow{ 2}{*}{ $\frac{P}{\sigma(P)}$} &
\multicolumn{1}{c}{$e$} &
\multirow{ 2}{*}{ $\frac{e}{\sigma(e)}$} &
\multicolumn{1}{c}{$i$} &
\multirow{ 2}{*}{ $\frac{i}{\sigma(i)}$} &
\multicolumn{1}{c}{$\mathcal{A}_2$} &
\multicolumn{1}{c}{$\sigma(\mathcal{A}_2)$} &
\multicolumn{1}{c}{$G$} &
\multicolumn{1}{c}{BP-RP} \\
& &
\multicolumn{1}{c}{(mas)} & \multicolumn{1}{c}{} &
\multicolumn{1}{c}{(mas)} & \multicolumn{1}{c}{} &
\multicolumn{1}{c}{(day)} & \multicolumn{1}{c}{} &
\multicolumn{1}{c}{} & \multicolumn{1}{c}{} &
\multicolumn{1}{c}{(deg)} & \multicolumn{1}{c}{} &
\multicolumn{1}{c}{} & \multicolumn{1}{c}{} &
\multicolumn{1}{c}{(mag)} & \multicolumn{1}{c}{(mag)} \\
\hline
508 (=14)  & 2548947538376055808  &8.1 & 24 & 12.2 & 31 & 1014.7 & 120 & 0.10 & 1.7 & 104.6 & 51 & 0.76 & 0.04 &19.9 & 0.60\\
520  & 2533660345315705344  &23.3 & 363 & 1.3 & 8 & 8.4 & 6980 & 0.98 & 8.6 & 102.2 & 2 & 0.70 & 0.09 &14.3 & 0.20\\
542  & 505072348532102784  &6.0 & 15 & 2.1 & 6 & 110.4 & 178 & 0.00 & 0.0 & 116.7 & 10 & 0.79 & 0.15 &20.2 & 0.98\\
544  & 5117511085745882496  &7.8 & 152 & 0.3 & 3 & 5.5 & 3637 & 0.68 & 1.5 & 64.1 & 3 & 0.71 & 0.28 &16.8 & --0.16\\
561  & 5179219492227904640  &10.3 & 192 & 0.4 & 5 & 3.7 & 7020 & 0.24 & 0.7 & 74.0 & 5 & 0.75 & 0.16 &17.2 & 0.06\\
572  & 5061713378897151616  &4.5 & 30 & 1.0 & 3 & 60.7 & 348 & 0.63 & 1.1 & 99.8 & 9 & 0.76 & 0.24 &18.9 & 0.19\\
574  & 4849332228272049792  &11.8 & 120 & 2.1 & 4 & 41.7 & 1569 & 0.73 & 4.7 & 106.1 & 22 & 0.74 & 0.19 &18.6 & 0.68\\
587  & 229458185411727104  &10.0 & 153 & 0.7 & 3 & 10.0 & 1874 & 0.58 & 2.0 & 121.9 & 9 & 0.79 & 0.26 &17.0 & 0.33\\
603  & 3418150890754354304  &17.2 & 102 & 1.7 & 9 & 17.3 & 1847 & 0.25 & 1.1 & 86.4 & 13 & 0.74 & 0.08 &18.2 & 0.62\\
654  & 5538106723269456896  &5.2 & 18 & 1.8 & 5 & 107.1 & 154 & 0.31 & 0.7 & 90.4 & 8 & 0.78 & 0.17 &19.9 & 0.63\\
658 (=172) & 904448889095016704  &6.5 & 17 & 4.7 & 14 & 338.2 & 149 & 0.24 & 1.8 & 74.0 & 29 & 0.77 & 0.07 &19.3 & 0.39\\
668 (=178)  & 5318560124080300544  &5.9 & 27 & 11.8 & 27 & 1611.9 & 28 & 0.27 & 4.4 & 115.8 & 58 & 0.74 & 0.04 &19.8 & 0.35\\
680  & 811572553486418560  &6.9 & 20 & 3.6 & 7 & 202.3 & 123 & 0.00 & 0.0 & 85.6 & 22 & 0.78 & 0.12 &19.9 & 0.59\\
687  & 797627619310545664  &6.8 & 7 & 4.5 & 7 & 321.7 & 65 & 0.37 & 1.3 & 87.5 & 6 & 0.72 & 0.14 &20.3 & 0.82\\
707  & 3870354528331257984  &27.0 & 428 & 0.5 & 4 & 1.3 & 11582 & 0.52 & 1.6 & 92.9 & 10 & 0.79 & 0.19 &17.1 & 0.73\\
724 (=231)  & 3539865659716746240  &6.6 & 76 & 16.7 & 8 & 2366.3 & 11 & 0.14 & 5.0 & 107.3 & 104 & 0.73 & 0.11 &17.7 & --0.09\\
735 (=239) & 3893966162580541184  &8.8 & 47 & 11.6 & 50 & 818.6 & 198 & 0.06 & 1.5 & 90.3 & 88 & 0.77 & 0.02 &19.0 & 0.93\\
741 (=244) & 6072725418843217664  &6.9 & 36 & 3.6 & 13 & 234.6 & 219 & 0.37 & 3.4 & 105.1 & 35 & 0.71 & 0.06 &19.5 & 0.32\\
742  & 1717816429674408320  &18.1 & 234 & 0.8 & 4 & 5.2 & 4829 & 0.45 & 1.5 & 120.7 & 10 & 0.72 & 0.18 &17.9 & 1.13\\
784  & 5900555508703944832  &8.1 & 8 & 7.1 & 5 & 500.2 & 100 & 0.73 & 3.0 & 45.7 & 3 & 0.72 & 0.18 &20.5 & 1.64\\
813  & 6034303126768350336  &4.8 & 4 & 4.3 & 4 & 435.5 & 21 & 0.12 & 0.3 & 77.4 & 9 & 0.79 & 0.30 &20.2 & 1.03\\
818  & 1420388600100976000  &6.2 & 14 & 12.5 & 3 & 1592.4 & 4 & 0.12 & 0.6 & 104.1 & 20 & 0.76 & 0.32 &20.5 & 1.24\\
835  & 5954008713152452608  &5.2 & 47 & 0.6 & 5 & 24.2 & 696 & 0.00 & 0.0 & 92.7 & 9 & 0.77 & 0.16 &18.1 & 0.03\\
841  & 4042893294747170560  &13.2 & 8 & 15.9 & 8 & 709.9 & 44 & 0.07 & 0.3 & 58.4 & 12 & 0.77 & 0.14 &20.0 & 0.87\\
846  & 6629770032740868864  &8.7 & 76 & 0.8 & 7 & 15.2 & 1371 & 0.11 & 0.4 & 112.4 & 13 & 0.73 & 0.10 &18.3 & 0.48\\
865 (=361)  & 6421088124566374912  &5.8 & 84 & 8.5 & 125 & 929.3 & 481 & 0.00 & 0.3 & 91.4 & 227 & 0.78 & 0.01 &17.8 & 0.27\\
868  & 2251878261265268096  &12.9 & 416 & 0.3 & 4 & 1.8 & 13097 & 0.55 & 2.1 & 98.1 & 11 & 0.71 & 0.18 &16.3 & --0.00\\
892  & 2018658371718619136  &13.8 & 165 & 0.6 & 4 & 5.0 & 4086 & 0.62 & 1.8 & 78.4 & 9 & 0.73 & 0.20 &18.0 & 0.61\\
904 (=396)  & 6680502220800907904  &6.3 & 15 & 11.3 & 22 & 1317.4 & 65 & 0.33 & 4.3 & 61.4 & 25 & 0.76 & 0.06 &20.1 & 0.64\\
937  & 6592245010850859136  &7.7 & 80 & 0.5 & 5 & 9.0 & 1625 & 0.00 & 0.0 & 75.0 & 6 & 0.78 & 0.16 &17.9 & 0.30\\
966  & 2828888597582293760  &4.9 & 137 & 0.2 & 5 & 4.5 & 4447 & 0.36 & 1.5 & 94.5 & 7 & 0.78 & 0.15 &16.0 & --0.15\\
983  & 1921373415371333632  &8.8 & 67 & 0.7 & 5 & 12.7 & 1049 & 0.22 & 0.2 & 62.0 & 5 & 0.70 & 0.15 &18.5 & 0.06\\
\hline
\end{tabular}
\end{table*}

\begin{figure}[h!]
    \centering
    \includegraphics[width=8cm]{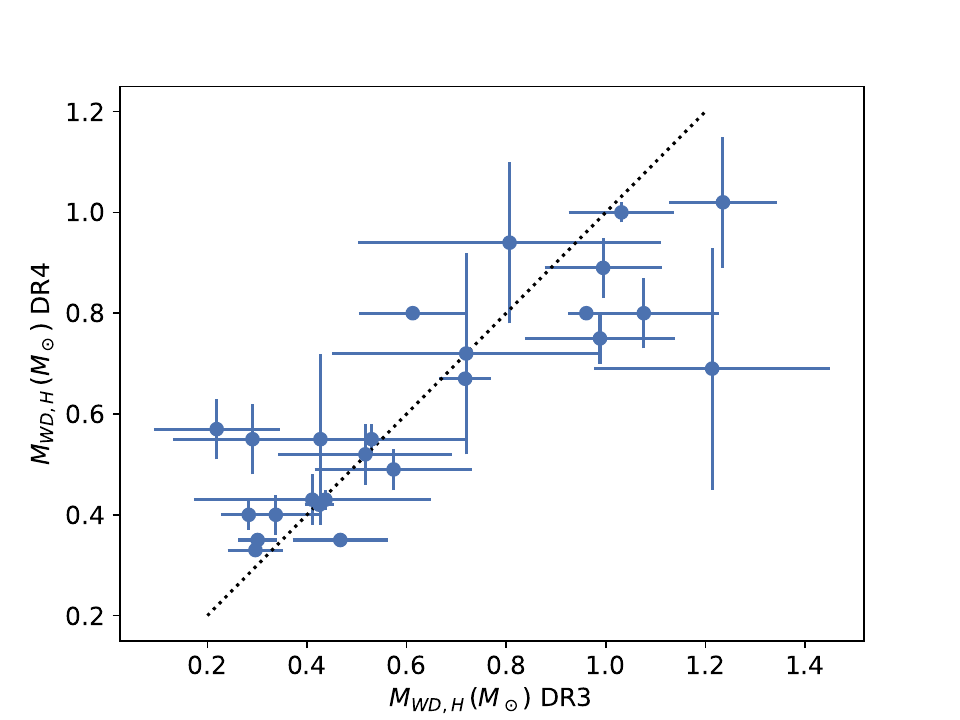}
    \caption{WD masses as fitted from DR4 data, compared to those of \citet{GentileFusillo2021}, that are based on DR3 data.}
    \label{fig:WDmass_DR3_DR4}
\end{figure}

\end{document}